\documentclass[review, 12pt]{elsarticle} %

\usepackage{amsmath,amssymb,amsfonts,mathrsfs}
\usepackage{bm}
\usepackage{braket}
\usepackage{graphicx}
\usepackage{float}
\usepackage{hyperref}
\usepackage{lineno}
\usepackage{algorithm}
\usepackage{algpseudocode}

\usepackage[numbers]{natbib}

\begin{document}

\begin{frontmatter}

\title{Measuring Coherence of an Electron Microscope via Mixed-Probe Ptychography}

\author[hub]{Anton Gladyshev\corref{cor}}
\ead{gladysan@hu-berlin.de}

\address[hub]{Department of Physics, Humboldt-Universitaet zu
Berlin, Newtonstrasse 15, 12489 Berlin, Germany}

\cortext[cor]{Corresponding author.}

\begin{abstract}
Iterative electron ptychography is a computational imaging technique which can jointly fit the specimen's transmission function, the illumination wavefront and various experimental parameters. It is a method of choice for material characterization at the finest scale, yet the analysis of the reconstructed beam is often overlooked with only a small number of methods available. This paper presents analytical expressions for the density operator describing an incoherent beam. Fitting the ptychographically reconstructed illumination to the derived physical model yields not only an aberration phase surface, but also a shape of an electron source and focal spread. This approach enables a robust analysis of ptychographic reconstructions and can be applied as a coherence measurement tool for characterization of electron microscopes. The method is demonstrated on data simulated via Monte Carlo sampling and on previously published experimental electron ptychographic reconstructions.
\end{abstract}


\end{frontmatter}

\section{Introduction}

Iterative ptychography is a computational phase retrieval technique \cite{hoppe_1, hoppe_2, hoppe_3, hoppe_4} widely applied in scanning transmission electron microscopy (STEM). As input, it requires a set of diffraction patterns acquired with a convergent beam at overlapping scan positions and enables reconstruction of the specimen's transmission function at unprecedented spatial resolution~\cite{muller_deep_subangstrom, chen_tcmulti,
muller_vibrations, tilt_correction, Gladyshev_caviar}. A key advantage of ptychography is an ability to compensate for incoherent scattering \cite{Thibault_mixed_state, maiden_mixed_obj, Diederichs_2023, Gladyshev_caviar}. Originally introduced for X-ray imaging  \cite{Thibault_mixed_state}, a mixed-state formalism decomposes partially coherent illumination into a small set of superposed states. Applications of this method to electron data demonstrated a possibility to reach sub-\AA ngström resolution even with a limited electron dose~\cite{chen_mixed_2020, Nguyen_2024}.

Following the formalism of Thibault and Menzel~\cite{Thibault_mixed_state}, the mixed-state illumination is described by a set of $N$ wavefronts $\left\{P_n\right\}_{n=1}^N$ and a density operator
\begin{equation}
    \hat{\rho} = \sum_{n=1}^N |P_n\rangle\langle P_n|.
    \label{eq:density_op}
\end{equation}
The diffraction pattern is modeled as a trace over the product of the far-field intensity operator $\hat{\mathcal{I}}$ and the density operator:
\begin{equation}
    I(\bm{q}) = \mathrm{Tr}\!\left\{\hat{\mathcal{I}}\,\hat{\rho}\right\}.
    \label{eq:intensity_trace}
\end{equation}

In its simplest form the operator $\hat{\mathcal{I}}$ can be written \cite{Thibault_mixed_state} as 

\begin{equation}
    \hat{I}=\hat{O}^\dagger \ket{\bm{q}}\bra{\bm{q}}\hat{O}, 
\end{equation}
where $\hat{O}$ is object's complex transmission function. In principle, multiple scattering \cite{muller_vibrations, Cowley1957_Multislice} and object's incoherence \cite{Thibault_mixed_state, Ziria_prb, Diederichs_2023, Gladyshev_caviar} can be included into this formalism, but since the subject of this study is the electron beam, the notation is kept simple. For the illumination, this representation of intensity formation is both general and complete: it captures all sources of probe incoherence simultaneously, regardless of their physical origin. Still, a fundamental difficulty arises when attempting to analyze the retrieved modes quantitatively. There are approaches enabling extraction of aberration coefficient from a coherent ptychographic probe \cite{Tizian_aberrations}. Further, the effective source shape can be recovered by back-propagating the incoherent modes to the source plane~\cite{CAO201871}, though this is rarely done in practice. More commonly, the coherence of the beam is assessed by the fraction of total intensity carried by each mode~\cite{Nguyen_2024}. To the best of the author’s knowledge, there is no method that can simultaneously characterize both spatial and temporal coherence of the beam \cite{Kirkland_book} and extract aberration coefficients \cite{Krivanek1999, Kirkland_book}. More general, in order to quantitatively characterize the beam in an electron microscope, one needs to perform multiple dedicated measurements \cite{1992Aosc, ZHENG201349, Yamasaki2025}.

In this paper an analysis method requiring only a ptychographic experiment is introduced. It relies directly on the probe density operator \cite{Thibault_mixed_state, Cao2017}, whose off-diagonal elements in reciprocal space admit a parametric fit that separates the incoherence mechanisms. The method requires only the reconstructed probe modes as input and returns physically interpretable beam parameters in physical units.

\section{Theory}

\subsection*{The probe density matrix in reciprocal space}

Let $A_n(\bm{k})$ denote the Fourier transform of the $n$-th
reconstructed probe mode $P_n(\bm{r})$, where $\bm{r}$ and $\bm{k}$ are the real- and reciprocal-space coordinates, respectively. The density matrix evaluated in reciprocal space
is defined for two independent wavevectors $\bm{k}$ and $\bm{k}'$ as
\begin{equation}
    \rho_{\bm{k},\bm{k}'}
    =
    \langle \bm{k}|\,\hat{\rho}\,|\bm{k}'\rangle
    =
    \sum_n A_n^*(\bm{k}')\,A_n(\bm{k}).
    \label{eq:rho_general}
\end{equation}
Its diagonal elements $\rho_{\bm{k},\bm{k}} =
\sum_n|A_n(\bm{k})|^2$ give the probe's power spectrum,
while the off-diagonal elements encode the mutual coherence between
different spatial frequencies.

Fitting a physical model to the full $\rho_{\bm{k},\bm{k}'}$ is
impractical, as it is a function of four real variables. A natural
and tractable choice is to evaluate it along cuts of the form
$\bm{k}' = \bm{k} \pm \frac{1}{2}\bm{q}$ for a set of fixed $\bm{q}$ values:
\begin{equation}
    \rho_{\bm{k}+\bm{q}/2,\,\bm{k}-\bm{q}/2}
    =
    \sum_n
    A_n^*\!\left(\bm{k}-\tfrac{\bm{q}}{2}\right)
    A_n\!\left(\bm{k}+\tfrac{\bm{q}}{2}\right).
    \label{eq:rho_def}
\end{equation}

The lens-shaped overlaps $A_n^*\!\left(\bm{k}-\tfrac{\bm{q}}{2}\right)A_n\!\left(\bm{k}+\tfrac{\bm{q}}{2}\right)$ closely resemble side-bands well known in  direct ptychographic algorithms \cite{ssb}. From a practical perspective, for fixed $\bm{q}$, $\rho_{\bm{k}+\bm{q}/2,\,\bm{k}-\bm{q}/2}$ is a complex-valued image in $\bm{k}$. As shown below, these particular off-diagonal elements admit a clean analytical factorization under a Gaussian random-variable model of partial coherence.

\subsection*{Random variable model of partial coherence}

Suppose the electron beam is described by a nominal coherent probe
$A(\bm{k}) = |\mathcal{A}(\bm{k})|\,\exp[-i\chi(\bm{k})]$, where
$|\mathcal{A}|$ is the aperture function and $\chi$ is the
aberration phase surface. Electrons experience a realization
of two independent Gaussian random variables: defocus fluctuation $\tilde{f}$ with a standard deviation $\Delta$ and an in-plane displacement $\bm{\tilde{r}}$ with a covariance matrix
\begin{equation}
    \Sigma_\text{pos}=\begin{pmatrix}\sigma_x ^2 \quad  \rho_{xy}\sigma_x \sigma_y\\   \rho_{xy}\sigma_x \sigma_y \quad \sigma_y^2\end{pmatrix},
\end{equation}

where $\sigma_x$,  $\sigma_y$ and $\rho_{xy}$ are standard deviations along x and y axes and their correlation coefficient.

A probe that is displaced by $\bm{\tilde{r}}$
acquires a phase ramp $\exp[-2\pi i\bm{k}\cdot\bm{\tilde{r}}]$ in Fourier
space. The phase factors separate from the coherent
product and the average over $p(\bm{\tilde{r}})$ reduces to the
characteristic function of the distribution:
\begin{align}
    \rho^{\text{sc}}_{\bm{k}+\bm{q}/2,\,\bm{k}-\bm{q}/2}
    &= \rho^{\text{coh}}_{\bm{k}+\bm{q}/2,\,\bm{k}-\bm{q}/2}
       \int p(\bm{\tilde{r}})\,\exp[-2\pi i\bm{q}\cdot\bm{\tilde{r}}]\,d\bm{\tilde{r}}
    \nonumber\\
    &= \rho^{\text{coh}}_{\bm{k}+\bm{q}/2,\,\bm{k}-\bm{q}/2}
       \underbrace{\exp\!\left(-2\pi^2\,\bm{q}^\top\Sigma_\text{pos}\,\bm{q}
       \right)}_{E_\text{sc}(\bm{q})}.
    \label{eq:sc_envelope}
\end{align}
The spatial coherence envelope $E_\text{sc}$ depends only on $\bm{q}$ and uniformly damps the density matrix slices as $|\bm{q}|$ increases.

Energy spread combined with the chromatic aberration coefficient
$C_c$, produces a Gaussian distribution of defocus fluctuations
$\tilde{f} = C_c\,\delta E/E_0$ with standard deviation
$\Delta$~\cite{Kirkland_book}. A defocus $\tilde{f}$ results in
a phase plate $\exp[-i\pi\lambda\,\tilde{f}\,|\bm{k}|^2]$. Using the
identity $|\bm{k}+\bm{q}/2|^2 - |\bm{k}-\bm{q}/2|^2 =
2\bm{k}\cdot\bm{q}$, the phase difference depends only on
$\bm{k}\cdot\bm{q}$, and averaging over $p(\tilde{f})$ gives:
\begin{align}
    \rho^{\text{tc}}_{\bm{k}+\bm{q}/2,\,\bm{k}-\bm{q}/2}
    &= \rho^{\text{coh}}_{\bm{k}+\bm{q}/2,\,\bm{k}-\bm{q}/2}
       \int p(\tilde{f})\,
       \exp[-2\pi i\lambda\,\tilde{f}\,\bm{k}\cdot\bm{q}]\,d\tilde{f}
    \nonumber\\
    &= \rho^{\text{coh}}_{\bm{k}+\bm{q}/2,\,\bm{k}-\bm{q}/2}
       \underbrace{\exp\!\left(-2\pi^2\lambda^2\Delta^2\,
       (\bm{k}\cdot\bm{q})^2\right)}_{E_\text{tc}(\bm{k},\bm{q})}.
    \label{eq:tc_envelope}
\end{align}
The temporal coherence envelope $E_\text{tc}$ depends on $\bm{k}\cdot\bm{q}$ and changes across the $\bm{q}$-slice.

\begin{figure}[H]
\centering
 \includegraphics[width=0.85\textwidth]{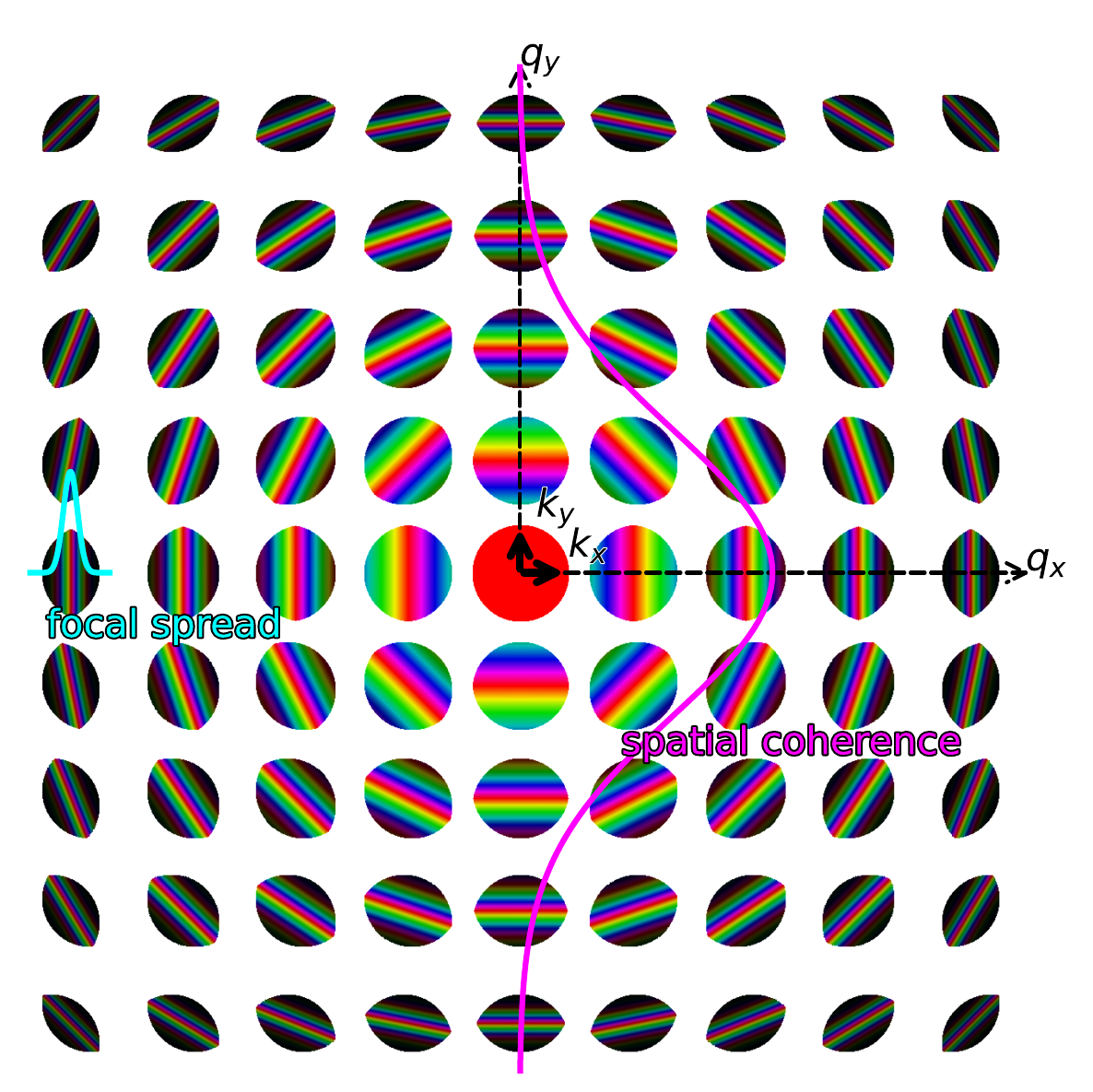}
\caption{
\textbf{Structure of the density matrix in Fourier space.} The discs represent various $\bm{q}$ entries of a density matrix defined in the Equation \ref{eq:rho_inc}. This example assumes a $60$ kV beam with a convergence angle of $30$ mrad and a defocus of $20$ nm. The color indicates complex phase arising from interference of two parabolic phases, the brightness of the color indicates amplitude of a particular $\rho_{k-q/2, k+q/2}$ entry. Magenta line demonstrates damping created by the partial spatial coherence and affecting high discs with large shift $|\bm{q}|$, the cyan line shows envelope created by focal spread that affects individual entries of each disc.
}
\label{fig:fig1}
\end{figure}

Since $\bm{\tilde{r}}$ and $\tilde{f}$ are independent, the two envelopes
multiply, giving the full incoherent probe density matrix whose structure is shown in Figure \ref{fig:fig1}:
\begin{align}
    \rho^{\text{inc}}_{\bm{k}+\bm{q}/2,\,\bm{k}-\bm{q}/2} =
    &A^*\!\left(\bm{k}-\tfrac{\bm{q}}{2}\right)
    A\!\left(\bm{k}+\tfrac{\bm{q}}{2}\right)
    \nonumber\\
    &\cdot\exp\!\left(-2\pi^2\left(\bm{q}^\top\Sigma_\text{pos}\,\bm{q} + \lambda^2\Delta^2\
                (\bm{k}\cdot\bm{q})^2  \right)\right).\label{eq:rho_inc}
\end{align}

\subsection*{Fitting procedure}

Given the reconstructed probe modes $\{A_n(\bm{k})\}$, the
ptychographically retrieved density matrix is evaluated
according to Equation \ref{eq:rho_def} at a set of momentum transfer vectors $\{\bm{q}_i\}$. The model density matrix
$\rho^\text{inc}$ is constructed from Eq.~\eqref{eq:rho_inc}
using $A(\bm{k}) = |\mathcal{A}(\bm{k})|\,\exp[-i\chi(\bm{k};\bm{C})]$,
where $|\mathcal{A}|$ is an aperture function, which can be estimated from the probe's power spectrum and $\chi$ is the
aberration phase expanded in Zernike polynomials with
Krivanek's coefficients $\bm{C}$~\cite{Krivanek1999, Kirkland_book}. The model is then matched to ptychographic density matrix via least-squares fit, the key steps of the procedure are summarized in Algorithm \ref{alg:analyse_probe_modes}.

\begin{algorithm}[ht!]
\caption{Probe-mode coherence analysis based on reciprocal-space density matrix}
\label{alg:analyse_probe_modes}
\textbf{Require:} Reconstructed probe modes $\psi_n(\mathbf{r})$; wavelength $\lambda$; reciprocal-space pixel pitch; initial aberrations $\mathbf{C}$; initial focal spread $\Delta$; initial spatial coherence $(\sigma_x,\sigma_y,\rho_{xy})$.\\
\textbf{1:}\quad Fourier transform the probe modes, crop the bright-field region, estimate a binary aperture mask $|\mathcal{A}(\mathbf{k})|$, and renormalize the modes inside the aperture.\\
\textbf{2:}\quad Select a set of momentum-transfer vectors $\{\mathbf{q}_i\}$ up to a chosen fraction of the aperture radius and evaluate the ptychographic density-matrix slices $\rho^{\mathrm{ptychography}}_{\mathbf{k}+\mathbf{q}_i/2,\mathbf{k}-\mathbf{q}_i/2}$ using Eq.~\eqref{eq:rho_def}.\\
\textbf{3:}\quad Build reciprocal-space grids, Krivanek aberration basis functions, and overlap masks for all selected $\mathbf{q}_i$.\\
\textbf{4:}\quad Nonlinear least squares\cite{scipy}:
\[
\theta^\star \leftarrow \arg\min_\theta \|r(\theta)\|_2,\qquad
\theta := (\mathbf{C},\,\Delta,\,\Sigma_{\mathrm{pos}},\,\mathbf{c},\,s),
\]
The residual vector is defined by stacking real and imaginary parts,
\[
r(\theta):=
\bigl[\,
\Re\{R(\theta)\}\;;\;\Im\{R(\theta)\}
\,\bigr],
\]
\[
R(\theta)=
\left\{
\rho^{\mathrm{ptychography}}_{\mathbf{k}+\mathbf{q}_i/2,\mathbf{k}-\mathbf{q}_i/2}
-
\rho^{\mathrm{inc}}_{\mathbf{k}+\mathbf{q}_i/2,\mathbf{k}-\mathbf{q}_i/2}(\theta)
\right\}_{i},
\]
where $\rho^{\mathrm{inc}}$ is given by Eq.~\eqref{eq:rho_inc}.\\
\textbf{Output:}\quad Fitted aberrations $\mathbf{C}^\star$, beam center $\mathbf{c}^\star$, focal spread $\Delta^\star$, spatial coherence parameters $\Sigma_{\mathrm{pos}}^\star$, modeled coherent probe, and fitted spatial coherence kernel.
\end{algorithm}

\subsection*{Converting fit parameters into discrete probe states}

While the fitting procedure described in the previous sections enables conversion of discrete probe states into physical values, doing the opposite, i.e. converting focal spread and source width into probe states, can also be practical. For example, an appropriate initial guess can significantly accelerate the convergence of iterative ptychography. One possibility evolves two key steps: Monte Carlo sampling and singular value decomposition. 

First, a coherent beam $A^{coh}(\bm{k}) = |\mathcal{A}(\bm{k})|\,\exp[-i\chi(\bm{k};\bm{C})] $ has to be created based on an aperture function and aberrations $\mathbf{C}$. Then, a large set of probe states can be sampled by defocussing and shifting the coherent probe. The corresponding Gaussian weights can be computed for given source shape and focal spread. Here, this set of probe realizations is defined as 
\begin{equation} 
    \bm{A}^{MC}=\{A_i^{MC}(\bm{k})\}_{i=1}^{N_{MC}},
\end{equation}
where the weights of the distributions are absorbed into amplitudes of the waves. From a numerical point of view, the set $\bm{A}^{MC}$ is an $N_{pix}\times N_{MC}$ matrix, where $N_{pix}$ is the total number of pixels in each state. Singular value decomposition of $\bm{A}^{MC}$ \cite{Cao2017} can be written as follows:
\begin{equation}
    \bm{A}^{MC}= U \Sigma V^\dagger, 
\end{equation}
where $U$ and $V$ are $N_{pix}\times N_{pix}$ and $N_{MC}\times N_{MC}$ unitary matrices, respectively, and $\Sigma$ is a rectangular diagonal matrix. The density matrix corresponding to Monte Carlo sampled states can be written as
\begin{equation}
    \rho^{MC}_{\bm{k},\bm{k'}}= \sum_{i=1}^{N_{MC}} A_i^{MC}(\bm{k}) {A_i^{MC}}^*(\bm{k'}) = U\Sigma^2 U^\dagger. \label{eq:svd}
\end{equation}
The columns of $U$ are essentially orthonormal coherent probe modes and the diagonal values of $\Sigma^2$, $\lambda_i$, are their weights. Keeping a small subset of most dominant probes enables approximating a continuous distribution with a small set of $N_{states}$ wavefronts. Moreover, given that the number of Monte Carlo samples is large enough to fully resemble a continuous distribution, the sum over the weights $\lambda$ used for the decompositions enables estimating an error $\mathcal{E}$:
\begin{equation}
    \mathcal{E}= 1-\frac{\sum_{i=1}^{N_{states}}\lambda_i}{{\sum_{i=1}^{N_{MC}}\lambda_i}}
\end{equation}

\section{Results}

\subsection*{Simulation}

\begin{figure}[H]
\centering
 \includegraphics[width=0.95\textwidth]{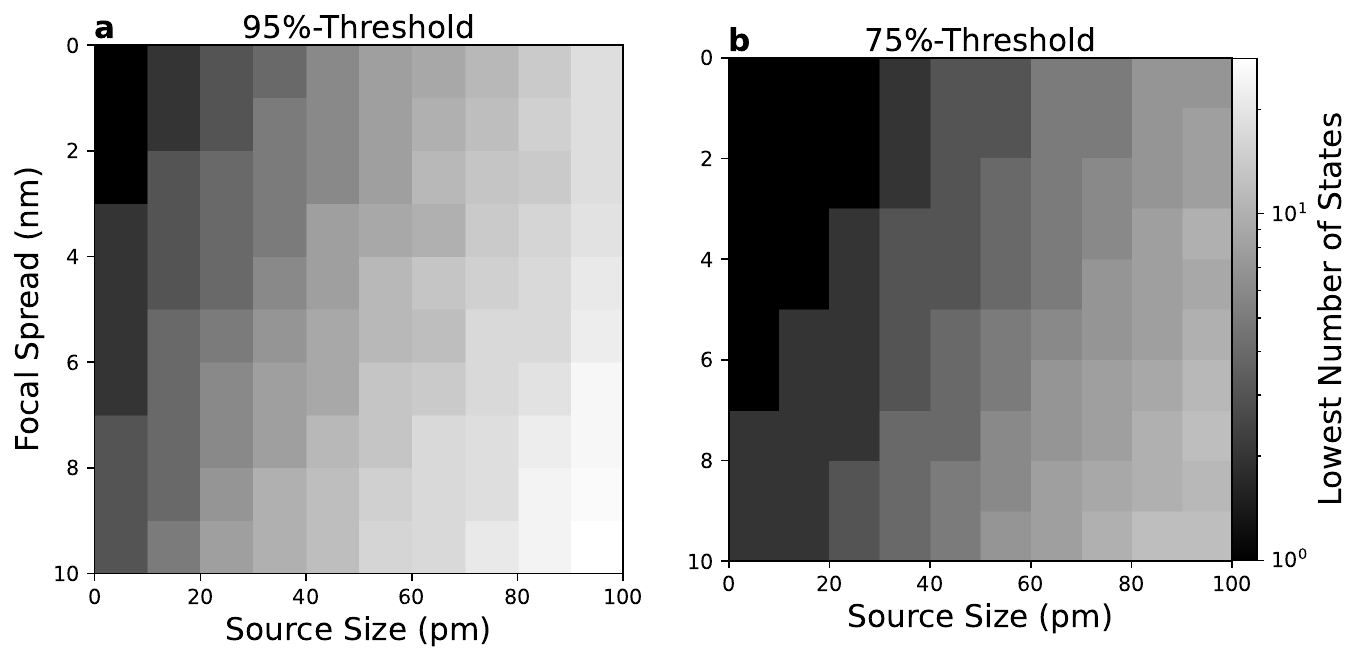}
\caption{
\textbf{Smallest number of probe states required to accurately represent a particular incoherent ensemble.} The horizontal and vertical axes report the standard deviation of the spatial  and defocus distributions, respectively. The gray value represents a number of column vectors of the $U$ matrix (orthogonal probe states) required to capture \textbf{a)} $95 \%$ and \textbf{ b)} $75\%$ of the total power of 256 randomly sampled realizations according to Equation \ref{eq:svd}. This test assumed a main coherent beam with an energy of $60$~keV, convergence angle of $30$~mrad and a defocus of $20$~nm.}
\label{fig:minnumber}
\end{figure}

First, the proposed formalism is used to test how many discrete probe states are required for a given degree of partial coherence. A beam with energy of $60$~keV, convergence angle of $30$~mrad and a defocus ($C_{10}$ in Krivanek's notation~\cite{Krivanek1999}) of $20$~nm was assumed. For a range of source sizes (standard deviations) between $0$ and $100$~pm and a range of focal spreads between $0$ and $10$~nm, $256$ randomly sampled probe configurations were generated and a singular value decomposition was performed according to the Equation \ref{eq:svd}. Then, the smallest number of modes necessary to capture at least  $75\%$ and $95\%$ of the original spectrum was determined. The results are summarized in Figure \ref{fig:minnumber}. Even for the most incoherent case ($\Delta=10$~nm and $\sigma=100$~pm), $27$ modes represent the ensemble well. The number of necessary states drops to $12$ if a small imperfection based on $75\%$-criterion is allowed. 

\begin{figure}[H]
\centering
 \includegraphics[width=\textwidth]{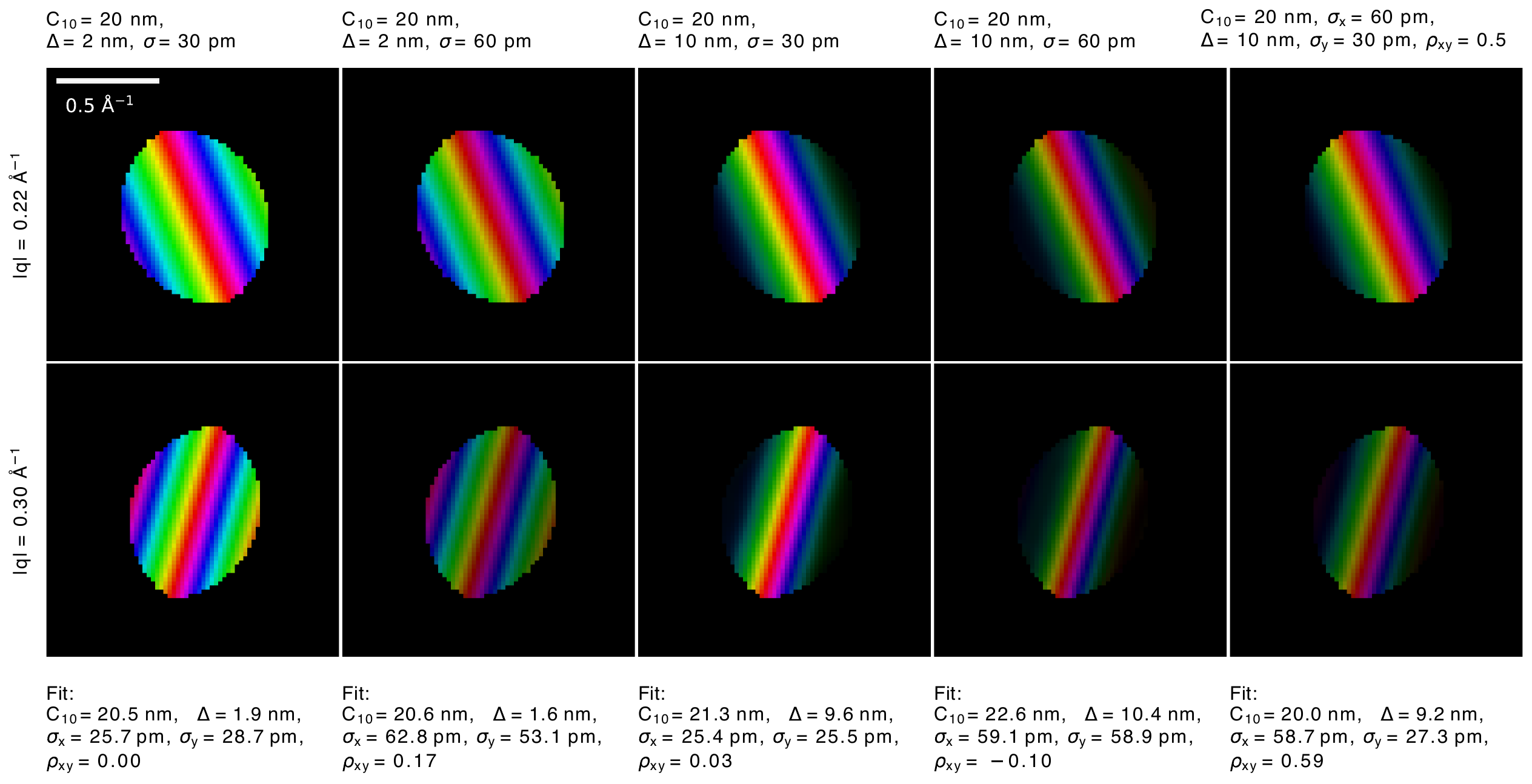}
\caption{
\textbf{Application of the proposed analysis method summarized in Algorithm \ref{alg:analyse_probe_modes} to simulated probe states}. A main coherent beam with an energy of $60$~keV, convergence angle of $30$~mrad and a defocus of $20$~nm and five different incoherence scenarios were tested: 1) $\Delta=2$~nm, $\sigma=30$~pm; 2) $\Delta=2$~nm, $\sigma=60$~pm; 3) $\Delta=10$~nm, $\sigma=30$~pm; 4) $\Delta=10$~nm, $\sigma=60$~pm; 5) $\Delta=10$~nm,  $\sigma_x=60$~pm,  $\sigma_y=30$~pm, $\rho_{xy}=0.5$. Each row shows two cuts of the density matrices at $\bm{q}=0.22$~Å$^{-1}$ and $\bm{q}=0.3$~Å$^{-1}$ and the fitted parameters are reported below.  
}
\label{fig:fit_sim}
\end{figure}

Benchmarks of the proposed coherence fitting algorithm assumed the same coherent wavefront and focused on four cases of incoherence combining focal spreads $\Delta=2$~nm and $10$~nm with radially symmetric spatial distributions $\sigma=30$~pm and $60$~pm as well as one case with a focal spread $\Delta=10$~nm and an elliptical source shape  ($\sigma_x=60$~pm, $\sigma_y=30$~pm, $\rho_{xy}=0.5$). For each case, the probe modes were generated based on the $95\%$ criterion and a fit based on the proposed Algorithm \ref{alg:analyse_probe_modes} was performed. The results are summarized in Figure \ref{fig:fit_sim}. The images in the individual panels show cuts of the density matrices at $\bm{q}=0.22$~Å$^{-1}$ and $\bm{q}=0.3$~Å$^{-1}$, calculated directly from discrete probe states using Equation \ref{eq:rho_def} without employing the analytical model. It is clearly evident that different coherence levels result in different damping profiles along $\bm{k}$ and $\bm{q}$. The nominal values and fit outcomes for each of four setups are reported above and below each row, respectively. In all cases the defocus value could be fitted with at most $0.8$~nm ($8\%$ relative error), the retrieved coherence parameters also lie close to the ground truth values. Parts of the discrepancies between ground truth and fit outcome can be attributed to the termination tolerance of the least squares fit implemented via open-source SciPy \cite{scipy} library. Overall, the proposed method can clearly distinguish between various coherence cases and can be applied to characterize a particular set of modes.

\subsection*{Experimental data}

To test the applicability of the proposed analysis to experimental data, it was applied to four previously published mixed-probe ptychographic reconstructions obtained with different reconstruction codes. Two of these datasets were produced within the author's research group using an in-house written code PyPty \cite{pypty}: a multislice ptychographic reconstruction of a twisted hexagonal boron nitride (hBN) bicrystal~\cite{Gladyshev_caviar}, hereafter referred to as hBN data, and a single-slice reconstruction of gold nanoparticles~\cite{Gladyshev_review}, hereafter referred to as gold nanoparticle data. The hBN dataset was acquired on a Nion Hermes STEM operated at an acceleration voltage of $60$~kV with a convergence semi-angle of $40$~mrad, whereas the gold nanoparticle dataset was recorded on a modified Zeiss GeminiSEM 500 scanning electron microscope equipped with a direct electron detector for transmission measurements and operated at a high tension of $30$~kV with a convergence semi-angle of $10$~mrad. The other two sets of probe modes were taken from publicly available reconstructions released by Nguyen \emph{et al.}~\cite{Nguyen_Zenodo_2024}. Specifically, the mixed-state reconstructions of a twisted bilayer WSe$_2$ reported in Ref.~\cite{Nguyen_2024} using PtychoShelves code \cite{PtychoShelves} and datasets acquired on two microscopes: a Thermo Fisher Scientific Talos operated at $200$~kV with a $10$~mrad convergence semi-angle, and a Thermo Fisher Scientific Themis operated at $80$~kV with a $24.9$~mrad convergence semi-angle, hereafter referred to as first and second WSe$_2$ data, respectively.

For the hBN and gold nanoparticle reconstructions, $5$ and $16$ probe modes were used, respectively. Nguyen \emph{et al.} used $10$ probe modes for both WSe$_2$ reconstructions~\cite{Nguyen_2024}.

\begin{figure}[p]
\centering
 \includegraphics[width=0.8\textwidth, height=1.5\textheight,keepaspectratio]{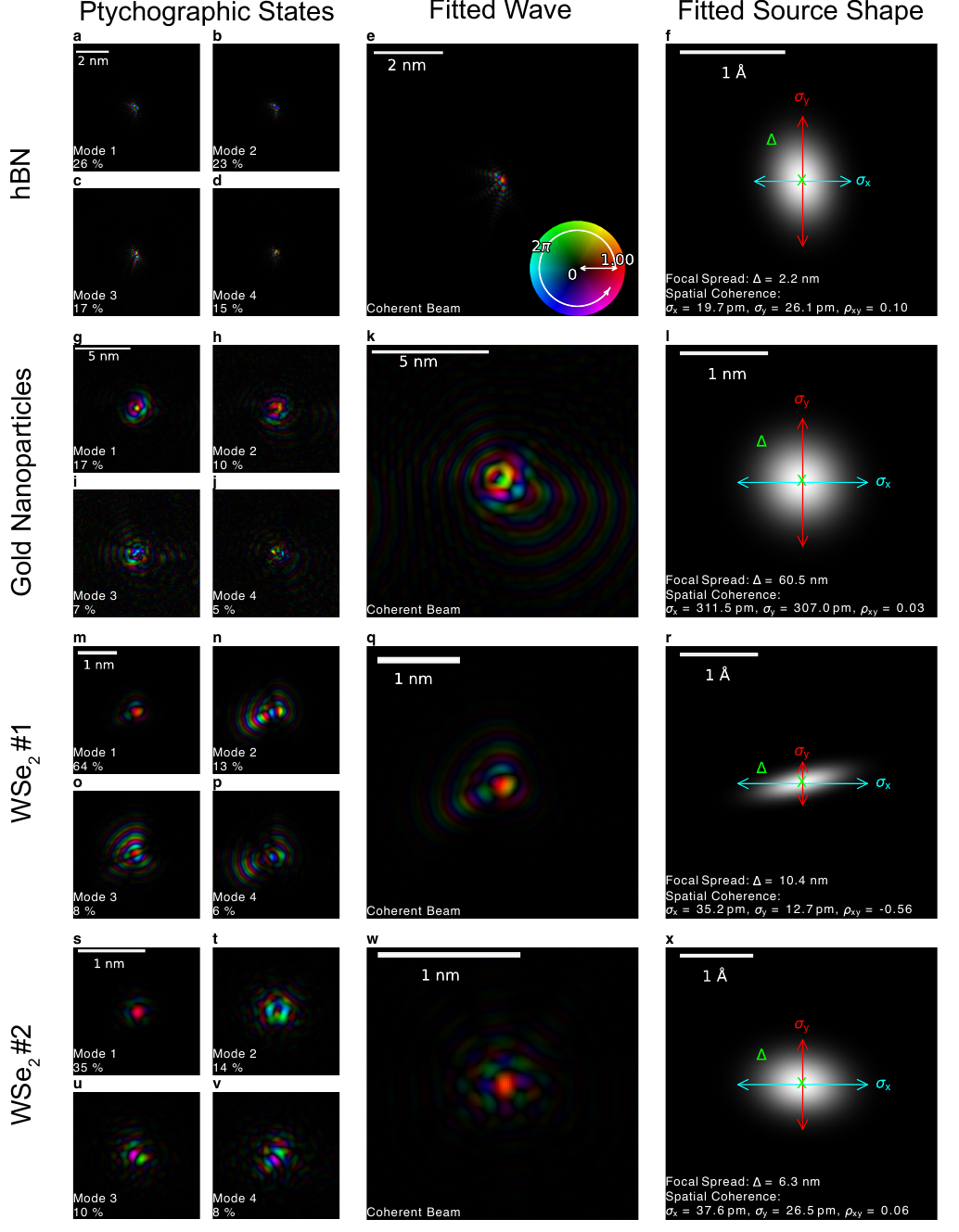}
\caption{
\textbf{Probe mode analysis applied to four published mixed-state ptychographic reconstructions.} The analysis of the hBN dataset~\cite{Gladyshev_caviar} is shown in panels \textbf{a–f}, the gold nanoparticle dataset~\cite{Gladyshev_caviar} in \textbf{g–l}, and two WSe$_2$ datasets~\cite{Nguyen_2024} in \textbf{m–r} and \textbf{s–x}, respectively. The panels on the left of each row show real-space complex wavefronts of the four most dominant probe modes as retrieved by the ptychographic reconstruction. The percentage of total intensity carried by each mode is indicated in the lower-left corner of each panel. Panels \textbf{e}, \textbf{k}, \textbf{q}, and \textbf{w} show the fitted coherent probe. The aperture function was estimated from the probe power spectra, and aberrations were fitted up to eighth order. The grayscale panels \textbf{f}, \textbf{l}, \textbf{r}, and \textbf{x} show the projected effective source shapes for each dataset. The cyan and red arrows indicate the source widths along the $x$ and $y$ axes, respectively, while the focal spread $\Delta$ describes the out-of-plane coherence broadening. The fitted temporal and spatial coherence parameters are reported in the lower-left corner of each panel.}
\label{fig:exp_figure}
\end{figure}

For each dataset, the results of the present analysis are summarized in Figure~\ref{fig:exp_figure}. The four most dominant probe states, together with the percentage of total intensity carried by each, are shown in the left column, while the outputs of the proposed fitting procedure are presented in the middle and right columns of Figure~\ref{fig:exp_figure}. In this representation, the in-plane width of the Gaussian envelope reflects partial spatial coherence, whereas the out-of-plane broadening is governed by the focal spread and thus quantifies partial temporal coherence.

A first qualitative observation is that the reconstructed probe modes differ substantially from one dataset to another, both in their spatial structure and in their intensity distribution. Nevertheless, the corresponding reciprocal-space density matrices can be fitted consistently by the same analytical model in all four cases. This behavior directly reflects the basis-invariant nature of the density operator. While the individual modes depend on a particular reconstruction scheme, the fitted density-matrix parameters remain stable and physically interpretable. In this sense, the present method converts mixed-state ptychography from a purely corrective numerical tool into a quantitative probe-diagnostic technique.

One should keep in mind that the width of the coherence envelopes reflects a combination of the actual incoherence of the electron beam and sample motion during data acquisition. For example, during the acquisition of the hBN dataset~\cite{Gladyshev_caviar}, no major issues with sample drift were encountered. Moreover, a sample thickness of approximately $12$~nm makes out-of-plane ``drumming'' vibrations negligible. Thinner samples, such as graphene, MoS$_2$, WSe$_2$, or other mono- or bilayers, can exhibit out-of-plane vibrations, which may increase the apparent focal spread. Further, sample stage instabilities can also broaden both spatial and focal distributions. Gold nanoparticle data shown in Figure \ref{fig:exp_figure} demonstrates the poorest coherence: the focal spread is approximately $61$~nm and the source width is approximately $0.3$~nm. Although these values are realistic for a worn down field emission gun of the used microscope, they are degraded by stage vibrations~\cite{Mueller_2025} and large sample drift acting against the scan direction. In the underlying dataset the scan step was nominally set to $0.25$~nm, but optimization of the scan grid yielded a step size of approximately $0.16$~nm. The strongly anisotropic spatial coherence recovered for the first WSe$_2$ dataset shown in Figure \ref{fig:exp_figure} ($\sigma_x = 35.2$~pm, $\sigma_y = 12.7$~pm, $\rho_{xy} = -0.56$) is unusual but not surprising. In some experiments the effective source shape is deliberately made elliptic, for example, it is a well-known technique in electron holography, where it is used to maximize fringe contrast perpendicular to the biprism filament~\cite{LEHMANN20049}.

\section{Conclusion}

By working with the reciprocal-space probe density matrix rather than with individual probe modes, the present method enables direct fitting of a parametrized statistical model. In contrast to the reconstructed mode basis, which may vary substantially depending on algorithmic details, the density matrix provides a stable and physically interpretable representation of the illumination. This makes it possible to extract projected source widths, source anisotropy, focal spread, and coherent aberration coefficients in physical units from mixed-state ptychographic reconstructions.

The method was validated on both simulated probe ensembles and four previously published experimental mixed-state reconstructions acquired on different microscopes and reconstructed using different numerical pipelines. In all cases, the fitted parameters were physically plausible and followed the expected hierarchy of instrument performance, from three dedicated scanning transmission electron microscopes to a substantially less coherent scanning electron microscope. At the same time, the present comparison should not be interpreted as a strict benchmark of the microscopes themselves, since a proper instrument-to-instrument comparison would require identical or closely comparable samples, careful control of drift and out-of-plane sample motion, and ideally multiple datasets acquired on each instrument. Much more importantly, the agreement was obtained across different reconstruction codes, PyPty~\cite{pypty} and PtychoShelves~\cite{PtychoShelves}.

These results demonstrate that reciprocal-space density-matrix fitting provides a robust basis for quantitative probe characterization in mixed-state ptychography. More broadly, the method shows that mixed-state ptychographic reconstructions can serve not only to compensate for incoherence, but also as a practical diagnostic of the effective coherence properties of the electron beam under real experimental conditions. In contrast to alternative approaches for measuring beam coherence and aberrations, which typically require dedicated experiments, the present method can recover all of these quantities within a single ptychographic reconstruction workflow. Further, because the approach requires only reconstructed probe modes as input, it can be applied retrospectively to existing datasets without any new measurements. One can therefore expect it to be broadly useful for microscope characterization, experimental optimization, and the interpretation of partially coherent ptychographic reconstructions.

\section*{Declaration of competing interests}

The author declares no competing interests.

\section*{Acknowledgements}

Author thanks Christoph T. Koch, Andrew Maiden, Benjamin Plotkin-Swing, Niklas Dellby, Tracy C. Lovejoy and Martin J. Humphry for useful discussions.

\section*{Funding}
Author discloses support for the research of this work from the Deutsche Forschungsgemeinschaft (DFG) in project no. 541930824.

\section*{Code Availability}
The source code for the ptychographic reconstruction package, including the functions used in present analysis, is hosted on GitHub at https://github.com/Anton-Gladyshev/pypty.

\newpage

\newpage

\newpage

\clearpage
\thispagestyle{empty}

\end{document}